\documentclass[prl,aps,reprint,superscriptaddress]{revtex4-2}
\usepackage{amsfonts}
\usepackage{amssymb}
\usepackage{amsmath}
\usepackage{graphicx}
\usepackage{epsfig}
\usepackage{color,xcolor}
\usepackage{orcidlink}
\setcitestyle{numbers,square,citesep={,\kern-.30em}}
\hypersetup{
	colorlinks=true,    
	pdfborder={0 0 0},
	citecolor=blue,
	urlcolor=blue,    
	linkcolor=blue,
}
\begin{document}

\title{Non-Hermitian Spectral Topology in Non-Abelian Hatano-Nelson Models}
\author{Chuhang  Zhang\orcidlink{0009-0009-1383-7479}}

\affiliation{School of Physics, Nankai University, Tianjin 300071, China}
\author{Linhu Li\orcidlink{0000-0002-5337-9646}}
\email{ lilinhu@quantumsc.cn}
\affiliation{Quantum Science Center of Guangdong-Hong Kong-Macao Greater Bay
Area (Guangdong), Shenzhen 518048, China}
\author{Liang Jin\orcidlink{0000-0003-1898-6317}}
\email{jinliang@nankai.edu.cn}
\affiliation{School of Physics, Nankai University, Tianjin 300071, China}

\begin{abstract}
Non-Hermitian systems with complex spectra display unique braiding
structures. In momentum space, the complex bands manifest as links and knots.
Recently, a non-Abelian Hatano-Nelson model was proposed via generalizing
the U(1) gauge field to an SU(2) gauge field, where the Hopf link was
demonstrated. Here, we systematically investigate the energy band braiding
of non-Abelian Hatano-Nelson models with long-range U(2) gauge fields. In these two-band models, we
find that the knotted band structure originates from the complex gauge
field, whereas the linked band structure does not. Furthermore, nontrivial
spectral topology gives rise to the skin effect, and we reveal that the
bipolar skin effect cannot emerge under a real Abelian gauge field with
uniform directional bias. Our findings elucidate the governing principles of
spectral topology that stem from the complex-valued and long-range properties of the
U(2) gauge field in non-Abelian Hatano-Nelson models, and would stimulate further investigations for the multi-band non-Abelian models.
\end{abstract}

\maketitle

\textit{Introduction}---Non-Hermitian topological phases of matter open a
new era of topological physics \cite%
{ashida2020non,bergholtz2021exceptional,ding2022non,okuma2023non,lin2023topological}%
. The discovery of prominent phenomena has advanced fundamentals and
applications in physics ranging from photonics \cite%
{pan2018photonic,weidemann2020topological,xiao2020non,wang2021generating},
acoustics \cite{zhu2018simultaneous,zhang2021observation,lu2025non},
mechanics \cite{ghatak2020observation,cui2023experimental}, and electrical
circuits \cite{liu2020gain,helbig2020generalized,wu2022non} to ultracold
atoms \cite{liu2019second,liang2022dynamic}. Hermitian systems have real eigenvalues, and studies of their topological properties focus on the eigenvectors in momentum space \cite
{bansil2016colloquium,ozawa2019topological,cooper2019topological}. By
contrast, the complex spectrum, as a unique characteristic of non-Hermitian
systems, possesses eigenvalue topology \cite%
{leykam2017edge,shen2018topological}, broadening the scope of topological
phenomena and dynamic behaviors to go beyond eigenvector topology. For
example, the spectral winding number on the complex energy plane provides a
direct signature of the non-Hermitian skin effect \cite%
{yao2018edge,zhang2020correspondence,okuma2020topological}, wherein the bulk
eigenstates become exponentially localized at the boundary \cite%
{lee2019anatomy,zhang2022review,wang2024non}. A more intricate case is the bipolar skin effect, characterized by the coexistence of skin modes on opposite boundaries~\cite{wang2021generating,zhang2021acoustic}. Intuitively, it emerges in systems with multiple hopping channels when the uniform directional bias, namely, all nonreciprocal hoppings being stronger toward the same direction, is  violated~\cite{zeng2022non}. Nevertheless, the necessity of this condition remains unclear, making it important to identify the concrete physical mechanism for realizing the bipolar skin effect.

A more intricate topological structure associated with winding trajectories is their linked and knotted geometries, which play an essential role across various fields~\cite{wu1992knot,dennis2010isolated,kleckner2016superfluid}. In non-Hermitian systems, the complex-energy bands can also braid into links or knots via band-structure engineering~\cite{wang2021topological,zhang2023observation,zhang2023experimental,li2023eigenvalue,fu2024braiding,long2024unsupervised,tong2025observation,cao2025topological,pu2025non,mao2026laser,yue2026detecting}. Just as nodal lines in semimetals can form links and knots in the Brillouin zone, thereby capturing key topological features of the bands~\cite{Yan2017nodal,bi2017nodal,yang2020jones,lee2020imaging}, such linked and knotted spectral structures enable a braiding-based topological classification of non-Hermitian models~\cite{hu2021knots}. Recently, spectral braiding has been reported in a non-Abelian Hatano-Nelson model, where Hopf links have been theoretically predicted and experimentally observed, and where non-Abelian gauge fields between $n$th-nearest-neighbor sites can realize a link with a braiding degree of $2n$~\cite{pang2024synthetic,chen2026implementing}. In parallel, growing interest in non-Abelian gauge fields has prompted the discovery of rich physics and intriguing phenomena in non-Hermitian topological lattices, including $Z_{2}$ non-Hermitian skin states~\cite{tang2026non}, the non-Abelian Aharonov-Bohm effect~\cite{wu2026non}, and non-Abelian gauge field induced Dirac cones~\cite{cheng2025non}. These findings highlight the role of non-Abelian nature in boundary localization and band structures, yet it is unclear whether and how they govern the spectral braiding topology unique in non-Hermitian systems.

Motivated by these developments, here we investigate  Hatano-Nelson models with long-range U(2) gauge fields and reveal the interplay between the complex-valued nature and the long-range nature of the gauge field. In these two-band models, we discover that complex gauge fields are necessary for knotted band structures, as proved using the non-Bloch method and exemplified with left-handed and right-handed trefoil and cinquefoil knots. Then we uncover the criteria for the emergence of the bipolar skin effect, demonstrating that it can appear even under a uniform directional bias, provided that the gauge field is non-Abelian or complex-valued. We further propose how the non-Abelian Hatano-Nelson models can be realized in topolectrical circuits.

\textit{Non-Abelian Hatano-Nelson model}---The Hamiltonian of the non-Abelian
Hatano-Nelson model is written as
 
 \begin{equation}
 	H=\sum_{l=-n}^m\sum_{j=1}^N C^{\dagger}_{j} t_l \boldsymbol{d}_l\cdot\boldsymbol{\sigma}C_{j+l},
 	\label{H}
 \end{equation}
where $C^{\dagger}_j=(a^{\dagger}_j,b^{\dagger}_j)$ and $C_j=(a_j,b_j)^T$ are the two component creation and annihilation operators of sublattices $\left(A_j,B_j\right)$, the vectors $\boldsymbol{d}_l=\left(d_{l,x},d_{l,y},d_{l,z}\right)$ satisfy $\left\vert \boldsymbol{d}_l\right\vert=1$, $\boldsymbol{\sigma}=\left(\sigma_x,\sigma_y,\sigma_z\right)$ are the Pauli matrices for pseudospin-1/2, and $m$ and $n$ denote the left and right hopping ranges. The system is under the open boundary condition (OBC) when $C_{N+l}=0$ and  the periodic boundary condition (PBC) when $C_{N+l}=C_{l}$. 
 
   The Hamiltonian is constructed under a U(2) gauge field $\boldsymbol{d}_l\cdot\boldsymbol{\sigma}$ acting on a pseudospin-$1/2$ space. The gauge field is non-Abelian if there exists an $l$ such that $[\boldsymbol{d}_l\cdot\boldsymbol{\sigma},\boldsymbol{d}_{-l}\cdot\boldsymbol{\sigma}]\neq0$.  Accordingly, the Abelian gauge field satisfies $[\boldsymbol{d}_l\cdot\boldsymbol{\sigma},\boldsymbol{d}_{-l}\cdot\boldsymbol{\sigma}]=0$ for all $l$. The matrix-valued couplings $t_l\boldsymbol{d}_l\cdot\boldsymbol{\sigma}$ and $t_{-l}\boldsymbol{d}_{-l}\cdot\boldsymbol{\sigma}$ represent left and right hoppings with distance $l$ and amplitudes $t_l$ and $t_{-l}$, respectively. It is noted that  the hopping amplitudes and the non-Abelian gauge field jointly contribute to the nonreciprocity $t_l\boldsymbol{d}_{l}\cdot\boldsymbol{\sigma}\neq t_{-l}\boldsymbol{d}_{-l}\cdot\boldsymbol{\sigma}$. Without loss of generality, all the amplitudes $t_l$ are taken as positive real values. Then, the gauge field is real if all the vectors $\boldsymbol{d}_l$ are real-valued, and  complex otherwise. 

\textit{Complex energy bands}---The two-band Bloch Hamiltonian of Eq.~\eqref{H} under PBC is
\begin{equation}
	H_k=\boldsymbol{D}\cdot\boldsymbol{\sigma},
	\label{Hk}
\end{equation}
where the vector $\boldsymbol{D}=(D_x,D_y,D_z)$ is given by
\begin{equation}
	\boldsymbol{D}=\sum_{l=-n}^{m}t_le^{ikl}\boldsymbol{d}_l.
	\label{D}
\end{equation}
The two energy bands of $H_k$ have the form of
\begin{equation}
	E_{\pm }=\pm\sqrt{-\mathrm{det}\left(H_k\right)}=\pm \sqrt{D_x^2+D_y^2+D_z^2}.
	\label{eigenvalue}
\end{equation}%
Spectral braiding is a unique topological  phenomenon of  the complex spectrum, counting the number of times two bands braid with each other in the $E$--$k$ space as $k$ varies from 0 to $2\pi$.  The topology is characterized by the braiding degree, defined as \cite{hu2021knots,wang2021topological} 
\begin{equation}
	\nu=\int_0^{2\pi}\frac{dk}{2\pi i}\frac{d}{dk}\ln\det\left(H_k-\frac{1}{2}\mathrm{Tr}H_k\right).
	\label{braiding}
\end{equation}
Even braiding degree represents a linked spectral structure, where two bands connect head-to-tail and form two nested loops, denoted as a link.  Such linked spectral structures are observed in non-Abelian Hatano-Nelson models \cite{pang2024synthetic,chen2026implementing}. Odd braiding degree represents the knotted spectral structure, where the head of each band connects to the other's tail, forming a single loop \cite{atiyah1990geometry}. We find that the complex  gauge field is necessary for the formation of knotted spectral structure, as proved below.  

With $e^{ik}$ taken as $z$, the characteristic polynomial $f(z)$ of the  braiding is obtained from \cite{zhang2020correspondence,li2020critical, tai2023zoology} 
 
\begin{align}
	\frac{f(z)}{z^{2n}}=-\mathrm{det}\left(H_k\right)=\sum_\sigma D_{\sigma}^2
	=\sum_{\langle i,j\rangle}t_it_j\boldsymbol{d}_i\cdot\boldsymbol{d}_j^\mathrm{T}z^{i+j}.
	\label{fz}
\end{align}
The braiding degree satisfies $\nu=n_{\mathrm{zeros}}-n_{\mathrm{poles}}$,
where $n_\mathrm{zeros}$ counts the zeros of $f(z)$ in the unit circle $\left\vert z\right\vert=1$ and $n_{\mathrm{poles}}=2n$ denotes the order of poles at $z=0$.  
Since the polynomial possesses at most $2(m+n)$ zeros inside the unit circle, the braiding degree is constrained to the range $\nu\in[-2n,2m]$. The distribution of these zeros is governed by the coefficients $t_it_j\boldsymbol{d}_i\cdot\boldsymbol{d}_j^\mathrm{T}$ appearing in $f(z)$. 

When the hopping amplitudes and gauge fields are real, all of these coefficients are real, leading to two consequences: (i) The complex solutions of $f(z)=0$  appear in conjugate pairs, ensuring that the total number of zeros inside the unit circle is even. (ii) The real solutions of $f(z)=0$ satisfy the relation $D^2_{\sigma}=0$, implying that these zeros are even-order. 

Therefore, $n_{\mathrm{zeros}}$ is even for a real gauge field, leading to the restriction of the braiding degree $\nu=n_{\mathrm{zeros}}-2n$ to even values. By contrast, when the gauge field is complex, two constraints vanish, permitting odd braiding degrees. Thus, the knotted spectral structures originate from the complex gauge field.  

\begin{figure}[t]
	\includegraphics[width=\linewidth]{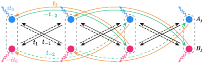} 
	\caption{Sketch of the non-Abelian Hatano-Nelson model in Eq.~\eqref{H2}. The sites $A_j$ ($B_j$) on the upper  (lower) part have an imaginary on-site potential $it_0$ ($-it_0$) colored in blue (red). The black solid and dashed lines represent left and right nearest-neighbor hoppings $t_1$ and $t_{-1}$ between different sublattices. The orange solid lines represent left next-nearest-neighbor hoppings $t_2$ between different sublattices. The green solid and dashed lines represent right next-nearest-neighbor hoppings $-t_{-2}$ and $t_{-2}$ from $A_j$ to $B_{j+2}$ and from $B_j$ to $A_{j+2}$.} 
	
	\label{fig1}
\end{figure}
 
\begin{figure*}[htbp]
	\includegraphics[width=0.85\textwidth]{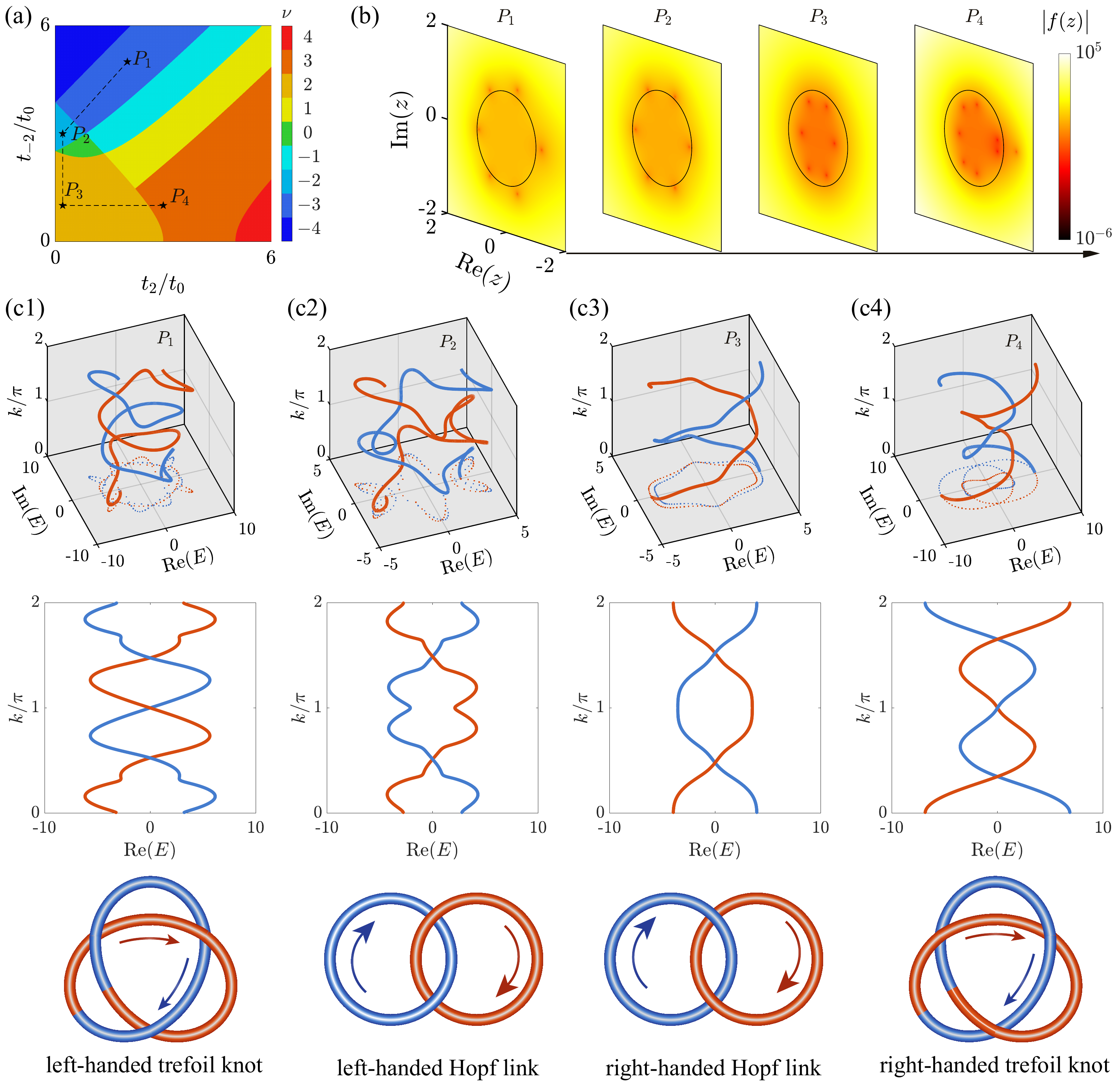} 
	\caption{Braiding of the model in Eq.~\eqref{H2}. (a) Phase diagram of braiding degree with different $t_2$ and $t_{-2}$, including all possible values. The braiding degrees from $P_1$ to $P_4$ are $\nu=-3,-2,2,3$. The parameters are $t_2/t_0=2,0.2,0.2,3$ and $t_{-2}/t_0=5,3,1,1$, respectively.  (b) Modulus of $f(z)$ on the complex $z$ plane for $P_1$ to $P_4$  in (a). The numbers of zeros in the unit circle are $1,2,6,7$, respectively. With a fourth-order pole, the braiding degrees calculated from $n_{\mathrm{zeros}}-n_{\mathrm{poles}}$ are $-3,-2,2,3$.    (c1--c4) Top panel: complex spectral structures in the $E$--$k$ space from $P_1$ to $P_4$ in (a). The dashed lines on $k=0$
		plane are the projections of spectra. Middle panel: spectrum on the $k$--$\mathrm{Re}(E)$ plane. Each crossing of two bands is defined as $+1$ or $-1$ when the orientation from the upper band to the lower is counterclockwise or clockwise. The braiding $\nu$ is equal to the summation of all crossings. Bottom panel: the knot and link diagrams. The structures exhibit left-handed trefoil knot,  left-handed Hopf link, right-handed Hopf link, and right-handed trefoil knot for $P_1$, $P_2$, $P_3$, and $P_4$, respectively. Other parameters are $t_1=3,t_{-1}=1,t_0=1$.} \label{fig2}
\end{figure*}

Now, we consider a concrete complex non-Abelian gauge field,  with the vectors $\boldsymbol{d}_{1}=\boldsymbol{d}_{-1}=\boldsymbol{d}_{2}=(1,0,0)$, $\boldsymbol{d}_{-2}=(0,i,0)$, $\boldsymbol{d}_0=(0,0,i)$. The Hamiltonian is
\begin{align}
	H&=\sum_{j=1}^N  t_1\left(a^{\dagger}_jb_{j+1}+b^{\dagger}_ja_{j+1}\right)+t_{-1}\left(a^{\dagger}_{j+1}b_{j}+b^{\dagger}_{j+1}a_{j}\right)\nonumber \\
	&+t_2\left(a^{\dagger}_jb_{j+2}+b^{\dagger}_ja_{j+2}\right)+t_{-2}\left(a^{\dagger}_{j+2}b_{j}-b^{\dagger}_{j+2}a_{j}\right)\nonumber\\
	&+it_0\left(a^{\dagger}_ja_j-b^{\dagger}_jb_j\right),
	\label{H2}
\end{align} 
and the Bloch Hamiltonian is given by 
 \begin{equation}
 	H_k=\begin{pmatrix}
 		it_0&H_{ab}\\H_{ba}&-it_0
 	\end{pmatrix},\label{Hk2}
 \end{equation}
 where $H_{ab}=t_1e^{ik}+t_{-1}e^{-ik}+t_2e^{2ik}+t_{-2}e^{-2ik}$, $H_{ba}=t_{1}e^{ik}+t_{-1}e^{-ik}+t_2e^{2ik}-t_{-2}e^{-2ik}$.  
Figure~\ref{fig1} shows the lattice schematic for Hamiltonian $H$, including imaginary on-site potentials, as well as nonreciprocal nearest-neighbor and next-nearest-neighbor couplings between the two sublattices $A_j$ and $B_j$. The measurement of the momentum-resolved complex spectrum is performed in electrical circuit experiments~\cite{cao2025topological,chen2026implementing}. Details on the electrical circuit realization of this model and the measurement of the braiding degree are provided in Supplemental Material A~\cite{supplement}.

\begin{figure*}[t]
	\includegraphics[width=1\textwidth]{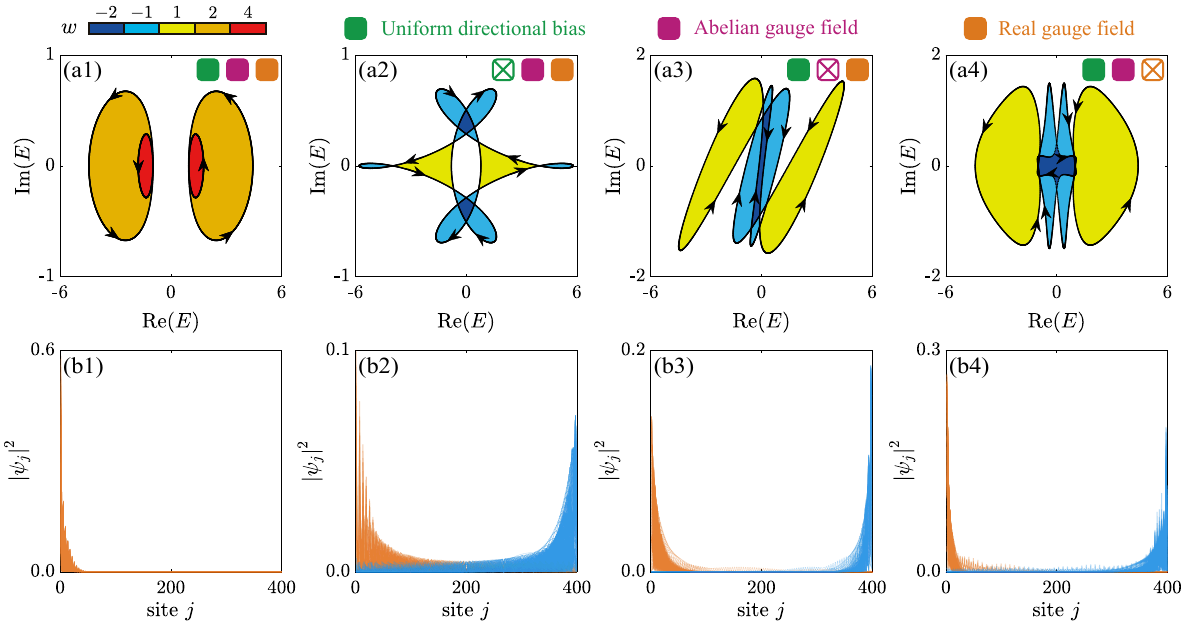} 
	\caption{Schematic of the conditions for preventing the emergence of bipolar skin effect.  The uniform directional bias (green), the Abelian condition (purple) and the real gauge field (orange) collectively induce the absence of bipolar skin effect. The PBC spectrum windings  are plotted in (a1)--(a4) and the corresponding OBC skin states are plotted in (b1)--(b4). (a1) and (b1)  The real gauge field, the Abelian  condition and the uniform  directional bias are simultaneously satisfied. The winding numbers are $2,4$ and all the eigenstates exhibit left-localized skin effect. The parameters are $t_0=1,t_1=1.5,t_{-1}=1,t_{2}=2,t_{-2}=1$, $\boldsymbol{d}_0=\boldsymbol{d}_{\pm2}=(1,0,0),\boldsymbol{d}_{\pm1}=(0,1,0)$. (a2) and (b2)  The uniform directional bias condition is violated with the relation $t_1>t_{-1}$, $t_2<t_{-2}$. The possible winding numbers are $-2,-1,1$ and the eigenstates include left-localized and right-localized states.  The parameters are $t_0=1,t_1=1.5,t_{-1}=1,t_{2}=1,t_{-2}=1.3$, $\boldsymbol{d}_0=\boldsymbol{d}_{\pm1}=\boldsymbol{d}_{\pm2}=(1,0,0)$.  (a3) and (b3)  The Abelian condition is violated with the relation $[\boldsymbol{d}_2\cdot\boldsymbol{\sigma},\boldsymbol{d}_{-2}\cdot\boldsymbol{\sigma}]\neq0$. The winding numbers  include $-2,-1,1$ and the eigenstates exhibit bipolar skin effect. The parameters are $t_0=1,t_1=1.1,t_{-1}=1,t_{2}=1.2,t_{-2}=1$, $\boldsymbol{d}_0=\boldsymbol{d}_{\pm1}=\boldsymbol{d}_2=(1,0,0),\boldsymbol{d}_{-2}=(0,1,0)$. (a4) and (b4) The gauge field is complex and the bipolar skin effect emerges. The parameters are $t_0=1,t_1=1.1,t_{-1}=1,t_{2}=1.1,t_{-2}=1$, $\boldsymbol{d}_0=\boldsymbol{d}_{\pm1}=\boldsymbol{d}_2=(1,0,0),\boldsymbol{d}_{-2}=(i,0,0)$.      } 
	\label{fig3}
\end{figure*}
The phase diagram of the braiding degree is shown in Fig.~\ref{fig2}(a) on the $t_2$--$t_{-2}$ parameter space. The possible braiding degree ranges from $\nu=+4$ to $-4$. The phase boundaries coincide with the emergence of exceptional points, where $E_+=E_-=0$, and the number of exceptional points equals the change of $\nu$ across the phase boundary. In Fig.~\ref{fig2}(c), we plot the complex spectra and their projections on the $k$--$\mathrm{Re}(E)$ plane for the cases from $P_1$ to $P_4$ as marked in Fig.~\ref{fig2}(a). The formed knots and links are the right-handed trefoil knot, left-handed trefoil knot, right-handed Hopf link, and left-handed Hopf link, having the braiding degrees $+3,-3,+2,-2$, respectively. Projecting the spectra on the $k$--$\mathrm{Re}(E)$ plane, the two bands exchange and form multiple crossings. A crossing is defined as $+1$ ($-1$) when the orientation from the upper branch to the lower branch is counterclockwise (clockwise). Their summation yields $\nu$. Odd braiding signifies odd times of band exchange on the $k$--$\mathrm{Re}(E)$ plane, resulting in a knotted structure. In Fig.~\ref{fig2}(b), we plot $\left\vert f(z)\right\vert$  on the complex $z$ plane for the cases from $P_{1}$ to $P_4$. With a fourth-order pole, the polynomials corresponding to these parameters  possess $1, 2, 6, 7$ zeros inside the unit circle, consistent with the prediction of $\nu=-3,-2,2,3$. The realizations of more complicated linked and knotted spectral structures, such as Solomon links 
	($\nu=\pm4$) and cinquefoil knots ($\nu=\pm5$),
	are further demonstrated in Supplemental Material B
	~\cite{supplement}.

\textit{Bipolar skin effect}---The spectral winding number is another topological invariant of the complex spectrum,  characterized by \cite{shen2018topological,zhang2020correspondence,kawabata2019symmetry}%
\begin{equation}
	w=\int_0^{2\pi}\frac{dk}{2\pi i}\frac{d}{dk}\ln\det\left(H_k-E_r\right),
	\label{winding}
\end{equation}
with $E_r$ a reference energy.  In an OBC system, $w>0$ or $w<0$ for a reference eigenvalue guarantees  the existence of left-localized or right-localized skin states. Comparing  Eqs.~\eqref{braiding} and
\eqref{winding}, the spectral braiding is equal to the winding for zero reference energy $E_r=0$, due to $\mathrm{Tr}\left(H_k\right)=0$. Therefore, the nonzero braiding degree promises the existence of skin states.
 
When positive and negative $w$ coexist for different reference energies, the left-localized and right-localized eigenstates emerge simultaneously, denoted as bipolar skin effect \cite{wang2021generating,cao2025topological}. We discover that this phenomenon cannot emerge under the real Abelian gauge field 
\begin{equation}
	\boldsymbol{d}_l\in \mathbb{R}^3, [\boldsymbol{d}_l\cdot\boldsymbol{\sigma},\boldsymbol{d}_{-l}\cdot\boldsymbol{\sigma}]=0,\label{eq10}
\end{equation}
 in the Hatano-Nelson models described by Eq.~\eqref{H}  with uniform directional bias, which is defined as the condition that the hopping amplitudes satisfy
\begin{equation}
	t_l>t_{-l} \mathrm{\quad or\quad}    t_l<t_{-l},\label{eq11}
\end{equation}
for all positive $l$. The conclusion is proved by introducing a one-band Hamiltonian, denoted as $\mathcal{H}$, whose possible winding numbers coincide with those of the original $H$. The problem thus reduces to determining whether the bipolar skin effect exists in $\mathcal{H}$. More details are provided in Supplemental Material C \cite{supplement}.

Figures~\ref{fig3}(a1) and \ref{fig3}(b1)
demonstrate the spectrum and eigenstates of a next-nearest-neighbor model,  with the hopping amplitudes satisfying  $t_2>t_{-2}, \ t_1>t_{-1}$ and the vectors taken as $\boldsymbol{d}_{\pm2}=\boldsymbol{d}_0=(1,0,0), \boldsymbol{d}_{\pm1}=(0,1,0)$. The real gauge field satisfies the Abelian condition. The winding numbers are $w=2,4$. Consequently, all the eigenstates are left-localized. In the following, we systematically discuss how the bipolar skin effect emerges when the constraints imposed by Eqs. \eqref{eq10} and \eqref{eq11} are relaxed in different ways. 

Firstly, it is easy to check that the violation of the uniform directional bias can generate the bipolar skin effect. For a one-band model with nearest-neighbor nonreciprocal couplings, all the eigenstates localize at the same boundary. When  long-range couplings  biased toward  the opposite direction are further introduced, some eigenstates may localize at the other boundary \cite{zeng2022non,rafi2024twisted}.  Figures~\ref{fig3}(a2) and \ref{fig3}(b2) plot the spectral winding and eigenstate distribution. The hopping amplitudes satisfy the relation $t_2<t_{-2}, t_{1}>t_{-1}$ and the vectors $\boldsymbol{d}_{\pm2},\boldsymbol{d}_{\pm1},\boldsymbol{d}_{0}$ are all taken as $(1,0,0)$ to eliminate the effects of non-Abelian and complex gauge field. The spectral winding numbers take values $-2,-1,1$ for all OBC eigenvalues. Thus, the eigenstates include both  left-localized and right-localized skin states. 

Secondly, a non-Abelian gauge field can also induce the bipolar skin effect. This originates from the additional pseudospin degree of freedom introduced by the gauge field, with the non-Abelian condition generating different spin-polarized terms responsible for the nonreciprocity of couplings. When the uniform directional bias induces the skin effect of single direction, the additional nonreciprocity induced by the non-Abelian gauge field can drive the appearance of skin modes at the opposite boundary. The interplay of these two mechanisms gives rise to the bipolar skin effect.  The results under the non-Abelian condition are shown in Figs.~\ref{fig3}(a3) and \ref{fig3}(b3), where the vectors are taken as $\boldsymbol{d}_2=\boldsymbol{d}_{\pm1}=\boldsymbol{d}_0=(1,0,0),\ \boldsymbol{d}_{-2}=(0,1,0)$ and the hopping amplitudes satisfy $t_{2}>t_{-2},\ t_{1}>t_{-1}$. The relation $[\boldsymbol{d}_2\cdot\boldsymbol{\sigma},\boldsymbol{d}_{-2}\cdot\boldsymbol{\sigma}]\neq0$ violates the Abelian condition. The spectral winding numbers take values $-2,\ -1,\ 1$ and the bipolar skin effect emerges. 

Thirdly, a complex gauge field can induce the bipolar skin effect even under an Abelian  gauge field with uniform directional bias. The complex field generates the phase difference between the couplings; this phase difference manifests as a global nonreciprocal flux across the system and may further lead to the skin effect even with equal-magnitude hopping amplitudes \cite{jin2019bulk,wang2019non,li2022non}. This phenomenon, combined with uniform directional bias, induces the bipolar skin  effect.  The results are shown in Figs.~\ref{fig3}(a4) and \ref{fig3}(b4), where the hopping amplitudes satisfy $t_2>t_{-2}, \ t_1>t_{-1}$, and the vectors are chosen as  $\boldsymbol{d}_2=\boldsymbol{d}_{\pm1}=\boldsymbol{d}_0=(1,0,0),\ \boldsymbol{d}_{-2}=(i,0,0)$. The gauge field  satisfies the Abelian condition  $[\boldsymbol{d}_2\cdot\boldsymbol{\sigma},\boldsymbol{d}_{-2}\cdot\boldsymbol{\sigma}]=0$ and $  [\boldsymbol{d}_1\cdot\boldsymbol{\sigma},\boldsymbol{d}_{-1}\cdot\boldsymbol{\sigma}]=0$. Notably, the bipolar skin effect still exists.
 
In summary, the bipolar skin effect requires competing nonreciprocal contributions with opposite directional preferences. We identify three underlying mechanisms to realize nonreciprocity: imbalanced hopping amplitudes, spin-polarization differences induced by non-Abelian gauge fields, or phase differences arising from complex gauge fields. Conventionally, skin effects are realized by introducing imbalanced hopping amplitudes to generate a unidirectional bias. When an additional nonreciprocity in the opposite direction is introduced via these three mechanisms, the bipolar skin effect emerges, as discussed above.

\textit{Conclusion---}We propose  non-Abelian
Hatano-Nelson models with long-range U(2) gauge fields, which manifest as  matrix-valued nonreciprocal couplings, 
and investigate the topological properties of the complex spectrum. In these two-band models, we find that complex gauge fields dictate the formation of knotted spectral structures, and we showcase both chiral trefoil knots. We further identify the exact criteria for the bipolar skin effect, proving its absence for any real Abelian gauge field with a uniform directional bias. Extending the system to a $(2s+1)$-band model using generalized Pauli matrices for pseudospin-$s$, non-Abelian gauge fields would give rise to more complicated spectral braiding (see Supplemental Material D)~\cite{supplement}. It is worthwhile to further explore multi-band systems and the rich spectral topology therein. Our findings not only uncover the spectral topology of non-Abelian Hatano-Nelson models but also pave the way for exploring the rich physics of complex non-Abelian gauge fields.

\textit{Acknowledgments}---We thank Tianyi He for helpful discussion. This work was supported by National Natural
Science Foundation of China (Grants No.~12525502 and No.~12475021).

\bibliographystyle{apsrev4-2}

\end{document}